\documentclass[letterpaper,twocolumn,10pt]{article}
\usepackage{usenix2019_v3}

\usepackage{tikz}
\usepackage{amsmath}
\usepackage{algorithm}
\usepackage{algpseudocode}
\usepackage{booktabs}
\usepackage{pifont}
\usepackage{graphicx}
\usepackage[table]{xcolor}

\usepackage{filecontents}

\newcommand{\tool}[0]{CanonSparse}

\begin{document}
%-------------------------------------------------------------------------------

%don't want date printed
\date{}

\title{CanonSparse: Replaying Sparse Computation Patterns\\
for Efficient Long-Context Reinforcement Learning}

\author{
{\rm Zhengding Hu, Zaifeng Pan, Chang Chen, Xinwei Qiang, Jiarui Luan, Qinheng Liu,}\\
{\rm Xiang Fang, Jixuan Ruan, Yue Guan, Steven Swanson, Yufei Ding}\\
\textit{University of California, San Diego}
}

\maketitle

%-------------------------------------------------------------------------------
\begin{abstract}
%-------------------------------------------------------------------------------

In this paper, we observe that sparse computation patterns, including sparse attention selections and expert routing decisions, can be replayed within and across the rollout and training stages in long-context RL to unlock new optimization opportunities. We introduce CanonSparse, a replay-based system for
efficient long-context RL with three key techniques:
(1) replay-guided index key compression and lossless
pruning using historical selections within
rollout groups;
(2) compact sparse attention selection replay from rollout
to training to eliminate redundant index computation;
(3) replay-guided joint token and expert placement to
reduce MoE execution costs.
Replay information enables CanonSparse to achieve efficiency
gains beyond standalone inference and training
optimizations. Experiments on DeepSeek-V3.2 and MiniMax-M3 show up to
2.64$\times$ end-to-end speedup over existing RL systems.

\end{abstract}

\section{Introduction}

Sparsity is becoming a fundamental design principle in modern large language model (LLM) architectures. Sparse attention~\cite{liu2025deepseek32, yuan2025nsa, child2019sparsetrans} restricts each token to attending to a subset of the preceding tokens, avoiding the quadratic computational cost of dense attention. Mixture-of-experts (MoE)~\cite{shazeer2017moe, fedus2022switch, liu2024deepseekv3} selectively activates a small subset of experts for each token, reducing the computational cost of large models. Together, these two forms of sparsity make it computationally feasible to scale LLMs to hundreds of billions of parameters and context lengths of up to millions of tokens~\cite{yang2025qwen251mtechnicalreport, xu2026deepseekv4, li2025minimax01}.

The growing context capacity of sparse LLMs is driving
reinforcement learning (RL) post-training toward increasingly
long contexts~\cite{wang2026loongrl, wan2025qwenlongl1}. RL is increasingly employed to enhance the capabilities of these models in solving complex, long-horizon tasks. For example, DeepSeek-V4.1~\cite{xu2026deepseekv41flash} scales its RL context length from 512K to 1M tokens. Emerging agentic workloads~\cite{jimenez2024swe, merrill2026terminalbench, xie2024osworld, jin2025searchr1} naturally drive this growth, as tool outputs and environmental observations accumulate in the context over successive interactions.

\begin{figure}
    \centering
    \includegraphics[width=\linewidth]{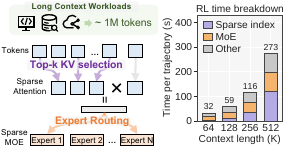}
    \caption{(Left) Two forms of computational sparsity in modern LLMs: sparse attention and MoE. (Right) RL execution time breakdown across context lengths using HiSparse~\cite{xie2026hisparse} for rollout and Megatron~\cite{shoeybi2019megatron} for training on Deepseek-V3.2.}
    \label{fig:intro_inefficiency}
\end{figure}

Despite this growing demand, existing RL frameworks suffer from low execution efficiency at long context lengths. RL frameworks typically integrate inference~\cite{kwon2023vllm, zheng2024sglang} and training~\cite{shoeybi2019megatron, zhao2023fsdp} engines, with system optimizations focusing on resource allocation and transitions across
stages~\cite{sheng2025hybridflow, hu2025openrlhf, slime_github, mei2025real, wu2025rollmux, gao2025rollart, hu2026jigsawrl}, as well as addressing
the long-tail rollout bottleneck~\cite{fu2026areal, gao2026rollpacker, qin2026seer, sheng2026laminar, zhong2025rlhfuse, zhong2025streamrl}. These optimizations do not directly address the growing execution costs associated with long contexts. As shown in Figure~\ref{fig:intro_inefficiency}, RL execution costs grow rapidly with context length,
with sparse attention selection and MoE execution
becoming the dominant bottlenecks.

Long contexts exacerbate the costs of determining and executing
sparse computation patterns.
For sparse attention, although the number of selected KV entries
remains bounded, the indexer must scan an increasingly large
context for each query, leading to growing memory and computation
costs~\cite{pan2026leansparse, fu2026spin}.
Sparse selections may also be repeatedly computed during rollout,
training forward passes, and activation recomputation.
For MoE, long contexts limit the number of independent trajectories
processed in each batch, reducing the opportunity to average out
expert workloads across trajectories.
Expert routing distributions also vary across different segments
of a single long trajectory~\cite{zhu2026probe}, making workload
balancing and communication optimization more challenging.

\begin{figure}[t]
    \centering
    \includegraphics[width=\linewidth]{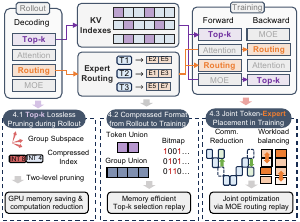}
    \caption{Overview of \tool{} and replay-based optimizations.}
    \label{fig:intro_replay}
\end{figure}

Existing optimizations for long-context and sparse LLMs
primarily focus on standalone inference~\cite{xie2026hisparse, wang2025echo, pan2026leansparse, bai2026indexcache, cheng2026gvr, yin2026litetopk, fu2026spin, deepseek2025eplb, zhu2026probe}
or training~\cite{deng2026hyscale, li2026mtraining, yang2026oom, yan2026fsa, cudnn_qsa}.
RL, in contrast, interleaves inference and training stages,
offering a unique opportunity to \textbf{reuse sparse
computation patterns} within and across stages.
Within the rollout stage, sparse attention patterns
exhibit strong similarity across consecutive decoding
steps and across trajectories in a GRPO group.
Across stages, training forward passes and activation
recomputation revisit the trajectories generated during
rollout, allowing exact replay of their recorded sparse
computation patterns.
Unlike prediction-based approaches, replay provides
actual sparse computation patterns before training begins,
enabling accurate workload estimation and proactive
execution planning.

Building on such opportunity, we introduce \tool{}, a replay-based system for long-context RL on sparse LLMs. As shown in Figure~\ref{fig:intro_replay}, \tool{} exploits sparse computation pattern replay to optimize three components of the RL pipeline:

\textbf{First}, to address the growing indexer costs at
long context lengths in rollout, we exploit the similarity of index
queries across consecutive decoding steps and trajectories
within a rollout group for shared index key compression.
Rescoring previously selected KV entries under the current
query provides a tight threshold for lossless index pruning, enabling GPU memory and index computation reduction.

\textbf{Second}, to eliminate repeated sparse attention
selection during training and improve rollout--training
consistency, we replay the selections recorded during rollout.
To address the growing replay metadata size at long
context lengths, we exploit the selection overlap across
neighboring tokens and trajectories within a rollout group.
A compact representation based on shared index unions
and hierarchical bitmaps reduces the storage and transfer
costs of replay.

\textbf{Third}, to address MoE workload imbalance and
communication overhead, we exploit the flexibility of
token placement enabled by sparse attention.
We record expert routing decisions during rollout
and jointly optimize token
and expert placement before training begins,
reducing cross-node communication and balancing
expert workloads.

In summary, this paper makes the following contributions:
\begin{itemize}
    \item We identify the performance bottlenecks of long-context
    RL on sparse LLMs and uncover unique optimization opportunities
    through sparse computation pattern replay within and across
    RL stages.

    \item We present \tool{}, a replay-based RL system with
    lossless index pruning, compact sparse selection replay,
    and joint token and expert placement, to address the bottlenecks of sparse attention and MoE in long-context RL.

    \item Experiments on DeepSeek-V3.2 and MiniMax-M3 demonstrate
    up to 2.64$\times$ end-to-end speedup over existing RL systems,
    achieving efficiency gains beyond standalone inference and
    training optimizations.
\end{itemize}

\section{Background and Related Work}

\subsection{Sparse LLMs and Bottlenecks}

Modern sparse LLMs make two types of input-dependent
sparse computation decisions for each token:

\noindent\textbf{Sparse attention} selects a subset of
preceding KV entries based on relevance scores computed
by an indexer.
DeepSeek Sparse Attention (DSA), adopted by
DeepSeek-V3.2~\cite{liu2025deepseek32} and
GLM-5~\cite{zeng2026glm}, selects the top-$k$ tokens.
MiniMax Sparse Attention (MSA)~\cite{lai2026minimaxmsa}
instead selects the top-$k$ token blocks based on the
maximum token score within each block, independently
for each GQA group.
Similar coarse-grained selection mechanisms are adopted
by Qwen3.8~\cite{qiu2026design} and
DeepSeek-V4~\cite{xu2026deepseekv4}.
Although attention operates only on selected KV entries,
the indexer must score all preceding tokens.

\noindent\textbf{Mixture-of-experts (MoE)} models activate
a subset of experts for each token based on routing
scores~\cite{shazeer2017moe, fedus2022switch, liu2024deepseekv3}.
Under expert parallelism (EP), tokens are dispatched
to their selected experts across GPUs through all-to-all
communication~\cite{chen2022ta, rajbhandari2022deepspeed}.
Input-dependent routing leads to uneven expert workloads
and communication volumes.
Routing distributions also vary across different regions
of long sequences, complicating load balancing and
communication optimization~\cite{zhu2026probe}.

\subsection{Reinforcement Learning and Frameworks}

Existing RL frameworks integrate high-performance inference~\cite{kwon2023vllm, zheng2024sglang} and training engines~\cite{shoeybi2019megatron, zhao2023fsdp} with optimizations for pipeline orchestration.
Synchronous frameworks optimize parallelism configurations, resource allocation, and weight synchronization across stages~\cite{sheng2025hybridflow, hu2025openrlhf, slime_github, mei2025real}.
Asynchronous frameworks relax stage dependencies to overlap rollout and training~\cite{fu2026areal, zhong2025streamrl, sheng2026laminar}.
Other efforts address the long-tail rollout bottleneck through request scheduling, migration, and speculative decoding~\cite{gao2026rollpacker, qin2026seer, wu2025rollmux, zhong2025rlhfuse, hu2026jigsawrl}.

Replay has recently been explored in RL for MoE models, initially to ensure routing consistency between rollout and training~\cite{ma2025stabilizingr3}, and subsequently to optimize expert load balancing and placement~\cite{shen2026routepack, jin2026relibra, zhou2026harnessingforemoe}.
However, existing replay-based performance optimizations primarily focus on expert routing, leaving the broader opportunities of sparse computation pattern replay in long-context RL underexplored.

\subsection{Optimizations for Long-Context LLMs}

\noindent\textbf{KV and activation memory management.} Inference systems optimize long-context inference through KV compression~\cite{sun2024shadowkv, hooper2024kvquant} and offloading~\cite{lee2024infinigen, pan2026kvflow, sheng2023flexgen, pan2026scalesim}.
Recent systems further exploit native sparse attention through KV offloading and prefetching~\cite{xie2026hisparse, wang2025echo}, and compress and offload indexer keys~\cite{pan2026leansparse} to reduce GPU memory consumption and increase decoding batch sizes. These systems primarily optimize standalone LLM serving,
focusing on TTFT and decoding throughput, without
exploiting the shared sparse computation patterns
across trajectories within an RL rollout group.

\noindent\textbf{Efficient sparse attention selection.}
Recent works reduce selection costs through cross-layer reuse~\cite{bai2026indexcache}, efficient top-$k$ computation~\cite{cheng2026gvr, yin2026litetopk}, and approximate relevance scoring~\cite{fu2026spin, pan2026leansparse}. However, approximate selection can introduce discrepancies in sparse attention patterns between rollout and training, potentially compromising RL training stability. This motivates lossless selection optimizations that reduce overhead while provably preserving the original top-$k$ selections. Other efforts optimize sparse attention execution through context parallelism~\cite{deng2026hyscale, li2026mtraining} and efficient sparse kernels~\cite{yan2026fsa, cudnn_qsa}.

\noindent\textbf{MoE optimization.} Existing systems address expert load imbalance through expert replication and dynamic placement~\cite{deepseek2025eplb, zhu2026probe, zhao2026craft}.
Computation-communication overlap techniques can further improve MoE execution efficiency by hiding communication latency behind computation~\cite{jin2026megascale, zhang2025comet, he2022fastermoe}.
Recent RL systems further exploit routing replay to optimize expert placement and workload scheduling before training~\cite{jin2026relibra, shen2026routepack, zhou2026harnessingforemoe, li2026sem-moe}.
However, these methods overlook both the variation of expert routing within long contexts and the coupling between MoE execution and sparse attention.

\noindent\textbf{RL for sparse LLMs.}
Sparse-RL and Sparrow introduce sparse attention during rollout for dense models and address the resulting train-inference mismatch~\cite{luo2026sparserl, zhou2026sparrow}. For natively sparse models, recent efforts ensure consistent sparse attention selections between rollout and training through deterministic computation~\cite{bai2026vllm-consistency} or indexer replay~\cite{miles2026}.
However, the large volume of data makes indexer replay expensive when the context grows, limiting its adoption in long-context RL.
\section{Motivation}

\begin{figure}[t]
    \centering
    \includegraphics[width=\linewidth]{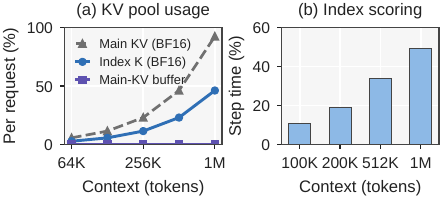}
    \caption{Memory and computation overheads of sparse selection at different context lengths, evaluated on MiniMax-M3 with 8 A100 GPUs. (a) Per-request GPU KV pool usage. (b) Proportion of decoding latency spent on index scoring.}
    \label{fig:mot1}
\end{figure}

\subsection{Sparse Selection Bottlenecks in Rollout}
\label{sec:mot-indexer}

Sparse attention limits the number of KV entries accessed during each decoding step, creating opportunities for KV memory optimization.
Existing systems like HiSparse~\cite{xie2026hisparse} and ECHO~\cite{wang2025echo} exploit this property by offloading the main KV cache to host memory and loading only the selected KV entries at each decoding step. However, sparse selection still requires scanning the entire preceding context.
As a result, the GPU memory footprint and computational cost of sparse selection grow linearly with context length, whereas those of sparse attention over the selected KV entries remain constant.

\noindent\textbf{Memory consumption.} Unlike the main KV cache, index keys cannot benefit from the same selective offloading mechanism, as they are
accessed at every decoding step.
As shown in Figure~\ref{fig:mot1}(a), the main-KV buffer
after offloading occupies only 0.1\% of the GPU KV pool
per request.
In contrast, the memory consumption of index keys grows
with context length, occupying approximately 6\% of the
KV pool at 128K tokens and 46\% at 1M tokens.
Index keys therefore become the primary constraint on
decoding batch size.

\noindent\textbf{Decoding latency.}
Sparse attention bounds the number of KV entries involved in attention computation, but the cost of sparse selection continues to grow with context length.
As shown in Figure~\ref{fig:mot1}(b), the proportion of decoding latency spent on index scoring increases from 11\% at 100K tokens to 49\% at 1M tokens.
This growing selection overhead, together with the shrinking decoding batch size, limits the rollout throughput of sparse LLMs at long context lengths.

\begin{figure}[t]
    \centering
    \includegraphics[width=\linewidth]{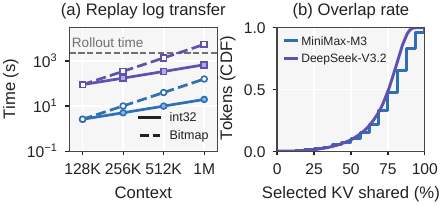}
    \caption{Overhead and compression opportunities of sparse selection replay. (a) Estimated replay metadata transfer time at different context lengths. (b) Distribution of sparse selection overlap between consecutive query tokens.}
    \label{fig:mot2}
\end{figure}

Existing approximate selection methods~\cite{pan2026leansparse, sivic2003video, fu2026spin} reduce indexer costs but may alter top-$k$ selections, exacerbating train-inference mismatch and compromising training stability in RL.
Exact top-$k$ optimizations~\cite{cheng2026gvr, yin2026litetopk, wang2025echo} reduce kernel overhead and computation but do not address the growing memory footprint.
This motivates lossless pruning that jointly reduces the memory and computational overheads of sparse selection.

\subsection{Sparse Selection Replay Overhead}
\label{sec:mot_replay_format}

Sparse attention selection with long context also accounts for a large fraction of execution time in the training stage. When training DeepSeek-V3.2 at 512K tokens, recomputing sparse selection accounts for 30\% of per-step runtime if performed only in the forward pass, and about 46\% if repeated during activation recomputation.
Thus, reusing the sparse selections already computed during rollout can eliminate redundant computations. More advantages include ensuring consistency between rollout and training~\cite{bai2026vllm-consistency, miles2026}. 

However, the growing volume of replay metadata makes sparse selection replay prohibitively expensive at long context lengths. Figure~\ref{fig:mot2}(a) illustrates the growing overhead of transferring sparse selection metadata across RL stages. For DeepSeek-V3.2, the metadata of a single GRPO step reaches 8.5\,TB at a context length of 512K tokens, exceeding the available GPU and host memory. Transferring such metadata alone can take hundreds of seconds.
Bitmaps do not alleviate this problem, as their size grows with context length and eventually becomes larger than the original index lists.

We observe, however, that sparse selections exhibit strong locality across neighboring query tokens, creating opportunities for compact encoding.
As shown in Figure~\ref{fig:mot2}(b), the median overlap in selected KV entries between consecutive tokens reaches 81\% in MiniMax-M3 and 75\% in DeepSeek-V3.2.
Over 90\% of tokens share approximately half or more of their selected KV entries with their preceding tokens. Such locality motivates us to design a compact representation that exploits the overlap in sparse selections across neighboring tokens for lossless compression.

\subsection{MoE Imbalance and Communication}

\begin{figure}[t]
    \centering
    \includegraphics[width=\linewidth]{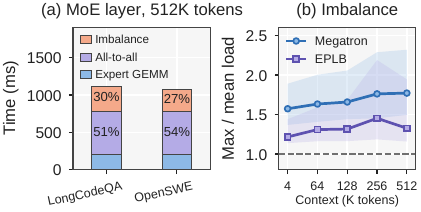}
    \caption{MoE execution overhead and workload imbalance in MiniMax-M3 on coding datasets~\cite{rando2025longcodebench, ahmad2026openswetrace} on 16 A100 GPUs. (a) MoE layer time breakdown. (b) Ratio of maximum to average expert workload as context length increases.}
    \label{fig:mot_moe_cost}
\end{figure}

Long-context training distributes tokens and experts across GPUs through context parallelism (CP) and expert parallelism (EP), respectively.
As shown in Figure~\ref{fig:mot_moe_cost}(a), all-to-all communication dominates MoE execution, accounting for 51--54\% of the MoE layer time.
Another 27--30\% stems from workload imbalance, measured as the additional computation and communication time relative to uniformly distributed workloads.

\noindent\textbf{Long contexts exacerbate expert load imbalance.}
Training steps with short sequences typically contain many independent requests, whose diverse expert preferences help average out expert workloads.
As context lengths grow, expert workloads become increasingly influenced by context-dependent routing patterns, which can vary across different segments of a single sequence.
As shown in Figure~\ref{fig:mot_moe_cost}(b), the maximum-to-average GPU load ratio increases by up to 19\% as context lengths grow, even with dynamic expert balance method~\cite{deepseek2025eplb}.

\begin{figure}[t]
    \centering
    \includegraphics[width=\linewidth]{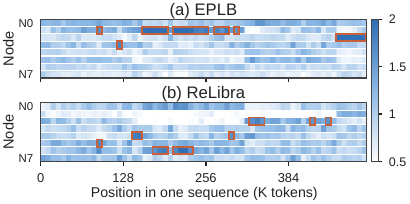}
    \caption{Expert load distribution across nodes along a 512K-token sequence in MiniMax-M3 under (a) EPLB and (b) ReLibra on 32 GPUs. Orange boxes highlight nodes with expert loads exceeding 1.6$\times$ the average node load.}
    \label{fig:mot_moe_shift}
\end{figure}

\noindent\textbf{Limitations of existing expert balancing methods.}
Existing methods dynamically adjust expert placement based on historical routing statistics~\cite{deepseek2025eplb, zhu2026probe}.
However, such placement decisions cannot effectively accommodate the varying expert preferences across different segments of a long sequence, as shown in Figure~\ref{fig:mot_moe_shift}(a). Recent RL systems exploit routing replay to further optimize expert placement and replication~\cite{jin2026relibra, shen2026routepack, zhou2026harnessingforemoe}.
ReLibra, for example, restricts fine-grained expert replication to within each node to avoid expensive cross-node expert transfers.
Although this improves load balance within each node, imbalance across nodes persists, as shown in Figure~\ref{fig:mot_moe_shift}(b).
Moreover, adjusting expert placement alone cannot effectively reduce cross-node communication, as tokens routed to the same expert are widely distributed across nodes. These limitations motivate joint optimization between token and expert placement with sparse pattern replay.

\noindent\textbf{Token placement opportunities enabled by sparse attention.}
Conventional context parallelism requires careful token partitioning to balance attention workloads across GPUs, as the causal attention cost of each token depends on its position in the sequence~\cite{wang2025wlb, chen2026zeppelin, gu2024loongtrain, brandon2023striped}.
Sparse attention relaxes this constraint by bounding the number of KV entries accessed by each query, allowing more flexible token placement across GPUs without introducing significant extra attention workload imbalance. Routing replay during rollout exposes the expert selections of individual tokens across all layers before training begins, creating a unique opportunity to jointly optimize token and expert placement in advance. Such token placement optimization is difficult in standalone training, as replaying forward-pass routing would only benefit the backward pass and incur redistribution of saved activations.

\section{\tool{}: Replay-based Optimization}

\tool{} selects sparse computation patterns, replays them across decoding steps, and passes them from rollout to training to guide computation and workload placement. This replay-based design enables three optimizations: (1) replay-guided sparse attention selection during rollout, (2) sparse attention selection replay from rollout to training, and (3) replay-guided token and expert placement during training.

\subsection{Lossless Index Pruning via Group Replay}

\label{sec:design-indexer}

The indexer repeatedly scans the entire context during decoding
(\S\ref{sec:mot-indexer}).
Existing coarse-to-fine indexing methods reduce this cost
through approximate scoring and exact rescoring
~\cite{pan2026leansparse, sivic2003video, sun2024shadowkv,tang2024quest},
but cannot guarantee exact top-$k$ selections.
Conventional lossless pruning methods based on geometric
bounds and triangle inequalities
~\cite{ram2012cone,elkan2003triangular,ding2015top}
suffer from the curse of dimensionality~\cite{koppen2000curse}, producing loose
score bounds that prune few candidates. In contrast, \tool{} exploits the overlap in query subspaces
across trajectories within the same
rollout group, enabling compact index key representations
and tighter score bounds for lossless pruning.

\begin{figure}
    \centering
    \includegraphics[width=\linewidth]{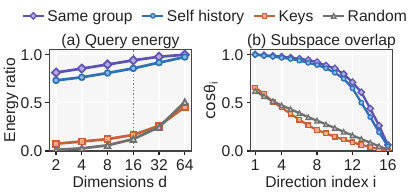}
    \caption{Shared query subspaces in rollout. (a) Query energy captured by different bases. (b) Subspace overlap, where $\cos\theta_i$ measures the alignment of the $i$-th principal direction pair between two 16-dimensional subspaces.}
    \label{fig:des-subspace}
\end{figure}

\noindent\textbf{Shared low-dimensional query subspace.}
We observe that index queries across decoding steps and
trajectories within a rollout group concentrate in similar
low-dimensional subspaces.
Let $\mathbf{q}_{r,t}$ denote the index query of trajectory
$r$ at decoding step $t$.
We construct a basis $U_d$ from the top $d$ principal
directions of historical queries and measure its coverage
of subsequent queries using the projected energy ratio:
\begin{equation}
    R(\mathbf{q}_{r,t},U_d) =
    \frac{\|U_d^\top\mathbf{q}_{r,t}\|_2^2}
    {\|\mathbf{q}_{r,t}\|_2^2}.
    \label{eq:query_energy}
\end{equation}
As shown in Figure~\ref{fig:des-subspace}, a 16-dimensional
basis learned from a trajectory's own history captures
82\% of subsequent query energy on MiniMax-M3, compared
with only 19\% using a basis learned from index keys.
Using queries from other trajectories within the same
rollout group further increases the captured query energy
to as much as 95\%.

\begin{figure}[t]
    \centering
    \includegraphics[width=0.95\linewidth]{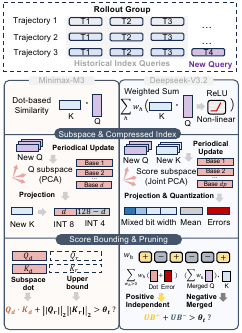}
    \caption{Replay-guided index key compression and lossless
score pruning for different indexers.}
    \label{fig:compress-des}
\end{figure}

\begin{figure}[t]
    \centering
    \includegraphics[width=\linewidth]{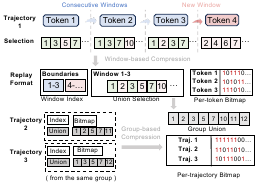}
    \caption{Two-level sparse selection compression within and across trajectories in a rollout group.}
    \label{fig:preplay_fomat}
\end{figure}

\begin{figure*}[t]
    \centering
    \includegraphics[width=\linewidth]{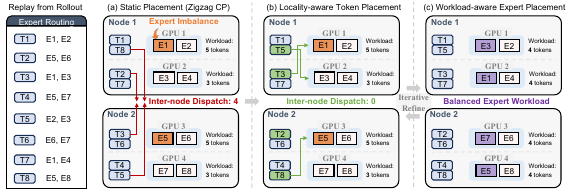}
    \caption{Joint optimization for token and expert placement. (a) Static placement with zigzag CP~\cite{brandon2023striped}, suffering from both inter-node dispatch and expert imbalance. (b) Token redistribution to reduce inter-node communication. (c) Expert reordering to balance expert workloads and reduce communication. The two placements are iteratively refined.}
    \label{fig:moe_optmization}
\end{figure*}

\noindent\textbf{Group-based index key compression.}
\tool{} uses historical index queries within a rollout
group to identify the dimensions that are most
important for index scoring.
Figure~\ref{fig:compress-des} illustrates the
compression strategies for two representative indexers.

\noindent\textit{Dot-product scoring.}
Since historical queries concentrate in a low-dimensional
subspace, we perform PCA on replayed queries and project
index keys onto the resulting basis.
For MiniMax-M3, we quantize the leading 16 principal
dimensions in INT8 and the remaining 112 dimensions
in INT4. We refresh the basis and re-encode cached
keys every 128 decoding steps, with each update costing
approximately one original index scoring step and an
estimated amortized overhead of less than 1\% of
the original indexer time.

\noindent\textit{Weighted nonlinear scoring.}
For multi-head indexers such as DeepSeek-V3.2,
we perform joint PCA on index keys and effective
queries, each formed by the weighted sum of query
heads activated by ReLU.
We apply mixed-bit quantization to dimensions that
contribute most to score variation and replace
less important dimensions with their means across
the shared prompt keys.
For DeepSeek-V3.2, we retain 64--96 quantized dimensions
depending on the layer.

\tool{} stores compressed prompt keys on the GPU and offloads the original keys to host memory.

\noindent\textbf{Lossless index pruning.}
Given the high selection overlap within a rollout group,
we first compute exact scores under the current query
for the union of keys selected by the group's trajectories
in the previous decoding step. We use the $k$-th largest score as the pruning
threshold $\theta_t$ and safely prune candidates
whose score upper bounds fall below it.

\noindent\textit{Dot-product scoring.}
We first compute the dot product along the principal
dimensions and bound the residual contribution using
the Cauchy--Schwarz inequality:
\begin{equation}
    \mathrm{UB} =
    Q_d \cdot K_d
    + \|Q_r\|_2 \|K_r\|_2
    + \epsilon,
    \label{eq:first_level_bound}
\end{equation}
where $Q_d$ and $K_d$ denote the quantized principal
components, $Q_r$ and $K_r$ denote the original residual
components, and $\epsilon$ bounds quantization and
numerical errors.
Since the residual key norm is precomputed, we can
prune candidates without accessing their residual
coordinates.
For the surviving candidates, we compute the residual
dot product using INT4 key coordinates to further
tighten the upper bound.

\noindent\textit{Weighted nonlinear scoring.}
We bound the dot-product errors using the stored
reconstruction error norms and the Cauchy--Schwarz
inequality. For positively weighted heads, we compute
their score upper bounds independently:
\begin{equation}
    \mathrm{UB}^{+} =
    \sum_{w_h>0} w_h
    \operatorname{ReLU}(Q_h\cdot\hat K+\epsilon_h).
\end{equation}
Since $\operatorname{ReLU}(x)\geq x$, we can remove
ReLU from negatively weighted heads and merge their
queries for an upper bound:
\begin{equation}
    \mathrm{UB}^{-} =
    \left(\sum_{w_h<0}w_h Q_h\right)\cdot\hat K
    + \epsilon^{-}.
\end{equation}
Here, $\hat K$ denotes the compressed key, and
$\epsilon_h$ and $\epsilon^{-}$ bound the respective
dot-product errors.
This reduces the computation for all negative heads
to a single dot product per key.
We prune candidates with
$\mathrm{UB}^{+}+\mathrm{UB}^{-}<\theta_t$.

For surviving candidates, we use replayed activation
patterns to construct additional merged queries and
refine the joint error bound. Finally, we retrieve
the original keys of the remaining candidates for
exact scoring, preserving the original top-$k$ selection.
On DeepSeek-V3.2 at 512K tokens, only 7\% of the keys
require exact scoring, enabling efficient index key
offloading. The pruning also reduces the number of
multiply-add operations compared to full index scan
(\S\ref{sec:ablation}).

\subsection{Compact Sparse Selection Replay}
\label{sec:design-replay}

\tool{} records sparse selections during rollout and replays
them during training, eliminating repeated index scoring and ensuring consistency. To reduce the storage and transfer overheads of replay,
\tool{} exploits selection redundancy across neighboring
tokens and trajectories within the same group.

\noindent\textbf{Window-based selection compression.}
Given the high overlap between neighboring selections
(\S\ref{sec:mot_replay_format}), \tool{} encodes the selections
of consecutive tokens collectively rather than independently.
For each layer and index head, we partition the sequence into
windows of consecutive tokens.
Within window $i$, we construct a shared selection set:
\begin{equation}
    \mathcal{U}_i =
    \bigcup_{t \in \text{window } i}\mathcal{S}_t.
    \label{eq:selection_union}
\end{equation}
Each token's selection $\mathcal{S}_t$ is represented as a bitmap over $\mathcal{U}_i$ rather than a list of absolute indices, allowing neighboring tokens to share index storage.

\noindent\textbf{Group-based union compression.}
We further observe that the unions of sparse selections overlap across trajectories within a group. At the second level, \tool{} merges these unions into a shared group union, stores each index only once, and uses bitmaps to represent the selections of individual trajectories. This second level of compression further reduces the storage overhead of the unions.

As shown in Figure~\ref{fig:preplay_fomat}, bitmap-based compression reduces the memory overhead of storing sparse selections, and group-based compression further eliminates redundant union data across trajectories within each rollout group.

\noindent\textbf{Distributed replay execution.}
The compressed data size varies across windows, whereas CUDA graphs require fixed-size buffers. To address this, we record sparse selections into a preallocated GPU ring buffer within the CUDA graph. A separate GPU stream compresses the recorded selections and asynchronously transfers them to the host memory.

During training, each CP rank retrieves the compressed windows and group unions required by its assigned tokens from host memory. A lightweight computation reconstructs token selections in parallel one layer ahead of their consumption. Decompression accounts for less than 1\% of the training step time and can be overlapped with model computation.
The recovered selections replace index scoring during both forward passes and activation recomputation.

\subsection{Joint Token and Expert Placement Optimization via Rollout Routing Replay}
\label{sec:design-moe}

With attention selection replay enabled, MoE execution becomes a more prominent bottleneck during training. \tool{} further exploits the replay data collected during rollout, specifically the expert routing decisions, to jointly optimize token and expert placement before training.
As illustrated in Figure~\ref{fig:moe_optmization}, \tool{} iteratively refines both placements to improve communication locality and balance expert workloads.

\noindent\textbf{Joint optimization problem formulation.}
Let $\mathcal{G}$ and $\mathcal{E}$ denote the sets of GPUs and experts, respectively, and $N(g)$ denote the node containing GPU $g$.
The expert selections $R_\ell(t)$ of each token $t$ at MoE layer $\ell$ are known from routing replay.
Following existing MoE placement strategies~\cite{deepseek2025eplb, jin2026relibra}, we allow each GPU to host $|\mathcal{E}|/|\mathcal{G}|$ primary experts and up to $B$ additional expert replicas.
\tool{} jointly optimizes three placement variables within this space:

\begin{itemize}
    \item \textit{Token placement}: the GPU $h(t)$ hosting token $t$, shared across all layers.
    \item \textit{Expert placement}: the GPU $p_\ell(e)$ hosting the primary copy of expert $e$ at layer $\ell$.
    \item \textit{Expert replication}: the GPU $r_\ell(n,e)$ hosting a replica of expert $e$ on node $n$, or $\bot$ if no such replica is placed.
\end{itemize}

Given a placement, each token-expert pair $(t,e)$ is dispatched from GPU $h(t)$ to GPU $s_\ell(t,e)$, where
\begin{equation}
    s_\ell(t,e) =
    \begin{cases}
        r_\ell(N(h(t)),e), & \text{if a local replica exists},\\
        p_\ell(e), & \text{otherwise}.
    \end{cases}
\end{equation}

Let $\mathcal{L}$ denote the set of MoE layers.
\tool{} jointly optimizes token placement $h$, expert placement $p=\{p_\ell\}_{\ell\in\mathcal{L}}$, and expert replication $r=\{r_\ell\}_{\ell\in\mathcal{L}}$ to minimize the MoE time:
\begin{equation}
    \min_{h,p,r} \sum_{\ell\in\mathcal{L}} T_\ell(h,p_\ell,r_\ell),
    \label{eq:placement_objective}
\end{equation}
where $T_\ell$ denotes the execution time of MoE layer $\ell$.

\noindent\textbf{Cost modeling and constraints.}
Given a placement, we estimate the MoE execution time based on the computation and communication workloads of each GPU.
Let $L_\ell(g)$ denote the number of token-expert pairs processed on GPU $g$, and $V_\ell^{\mathrm{inter}}(g)$ and $V_\ell^{\mathrm{intra}}(g)$ denote the maximum of its send and receive volumes for inter-node and intra-node communication, respectively.
We model $T_\ell$ as
\begin{equation}
    T_\ell =
    c_0 + \alpha \max_g L_\ell(g)
    + \max_g \left\{
        \beta V_\ell^{\mathrm{inter}}(g),
        \gamma V_\ell^{\mathrm{intra}}(g)
    \right\},
    \label{eq:moe_layer}
\end{equation}
where $\alpha$, $\beta$, and $\gamma$ denote the unit costs of expert computation, inter-node communication, and intra-node communication, and $c_0$ captures placement-independent overhead.
These parameters are determined based on the hardware characteristics and the MoE layer profiling.

The optimization is subject to the expert capacity constraints
and a token balance constraint. For each token chunk $c$,
each GPU is assigned $|c|/|\mathcal{G}|$ tokens to preserve
attention workload and activation memory balance.
The chunk size is determined by the available GPU memory.

\begin{algorithm}[t]
\caption{Iterative joint token and expert placement.}
\label{alg:placement}
\begin{algorithmic}[1]
\Require Routing replay $R_\ell(t)$, chunks $\mathcal{C}$,
replica budget $B$, round budget $\rho$
\Ensure Placement $(h^*,p^*,r^*)$

\State Initialize balanced token placement $h$ with zigzag CP
\State $J^* \gets \infty$
\For{$j=1,\ldots,\rho$}
    \ForAll{MoE layers $\ell$ in parallel}
        \State Construct demand matrix $D_\ell$
        \For{expert $e$ in decreasing workload order}
            \State Find GPU $g$ that minimizes $T_\ell$
            \State Assign expert $e$ to GPU $g$
        \EndFor
        \State Greedily allocate replicas minimizing $T_\ell$
    \EndFor
    \ForAll{token chunks $c\in\mathcal{C}$}
        \ForAll{$i\in c$}
            \State Compute node preferences $A(i,n)$
            \State $\Delta_i \gets \max_n A(i,n) -
            \text{second-max}_n A(i,n)$
        \EndFor
        \State Initialize node capacities
        \For{$i\in c$ in decreasing $\Delta_i$}
            \State Select available node $n$ with max $A(i,n)$
            \State Assign $i$ to $n$ and update capacity
        \EndFor
        \State Repeat placement within nodes at GPU level
    \EndFor
    \State Evaluate $J=\sum_\ell T_\ell$ using $(h,p,r)$
    \If{$J < J^*$}
        \State $(h^*,p^*,r^*)\gets(h,p,r)$
        \State $J^*\gets J$
    \EndIf
\EndFor
\State \Return $(h^*,p^*,r^*)$
\end{algorithmic}
\end{algorithm}

\noindent\textbf{Iterative placement optimization.}
The joint placement problem has a large combinatorial search space due to the coupling between token and expert placement across layers, making exact optimization prohibitively expensive.
\tool{} decomposes the problem into two subproblems
and alternates between their optimization, as shown
in Algorithm~\ref{alg:placement}.

\textit{Expert placement optimization.}
Given a fixed token placement, expert placement can be
optimized independently for each MoE layer, balancing
expert workloads and reducing cross-GPU communication.
\tool{} constructs a demand matrix $D_\ell[g,e]$,
recording the number of tokens on GPU $g$ routed to
expert $e$ at layer $\ell$.
\tool{} assigns experts in decreasing order of their
workloads, placing each expert on the GPU that minimizes
the estimated layer execution time.
Expert replicas are then greedily allocated based on
their reductions in execution time until the replica
budget is exhausted or no further improvement is available.

\textit{Token placement optimization.}
Given a fixed expert placement, \tool{} places tokens
near their selected experts across all MoE layers.
Let $\hat{s}_\ell(n,e)$ denote the GPU serving expert
$e$ at layer $\ell$ for a token placed on node $n$,
using a local replica if available and the primary
expert otherwise.
The preference of token $i$ for node $n$ is
\begin{equation}
    A(i,n) =
    \sum_\ell \sum_{e\in R_\ell(i)}
    \mathbf{1}[N(\hat{s}_\ell(n,e))=n],
    \label{eq:token_preference}
\end{equation}
which counts the expert accesses served locally on node $n$.
Let $\Delta_i$ denote the difference between the highest
and second-highest values of $A(i,n)$.
For each token chunk $c$, tokens are processed in
decreasing order of $\Delta_i$, assigning each token
to its highest-scoring node with remaining capacity.
The same procedure is repeated within each node
using GPU-local expert accesses, until each GPU is assigned $|c|/|\mathcal{G}|$ tokens.

\section{Implementation}
\label{sec:impl}

\tool{} builds on SGLang~\cite{zheng2024sglang} and Megatron~\cite{shoeybi2019megatron} for rollout and training engines, respectively.

\noindent\textbf{KV cache management.}
\tool{} adopts hierarchical KV cache management
from HiSparse~\cite{xie2026hisparse}.
We retain prefix sharing within rollout groups and
incrementally offload the main KV cache during chunked
prefill. During decoding, each GPU fetches only the
selected KV entries missing from its local cache.
KV transfers account for only 6--12\% of decoding time. We therefore focus our optimizations on indexer execution.

\noindent\textbf{Replay implementation.}
We implement the selection codec using CUDA kernels
and the placement planner using NumPy on host CPUs.
\tool{} realizes expert placement and replication by
remapping replayed expert IDs to physical expert slots,
reusing Megatron's existing all-to-all dispatcher.

\noindent \textbf{AI coding agent usage.} We used AI coding agents to assist with implementation. The research insights, system design, and optimization techniques were developed by the authors.

\section{Evaluation}

\begin{figure}[t]
    \centering
    \includegraphics[width=\linewidth]{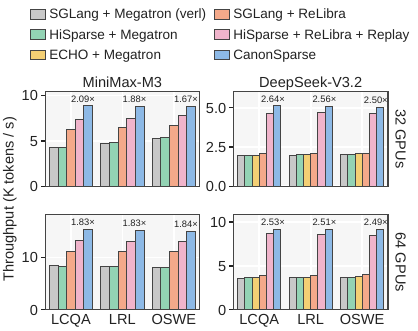}
    \caption{Synchronous RL pipeline throughput across models, workloads and GPU configurations.}
    \label{fig:e2e}
\end{figure}

\subsection{Experimental Setup}

\noindent\textbf{Hardware platforms.} We evaluate \tool{} on a GPU cluster, where each node
contains four NVIDIA A100 GPUs (80\,GB memory each) connected
via NVLink, a 64-core AMD EPYC 7763 CPU, and
256\,GB of DDR4-3200 host memory.
Each GPU connects to the host via PCIe 4.0 $\times$16.
Inter-node communication uses four HPE Slingshot-11
NICs per node, each providing 200\,Gb/s bandwidth.

\noindent\textbf{Models.}
We mainly evaluate two sparse-attention MoE models:
\emph{MiniMax-M3} (427B) and \emph{DeepSeek-V3.2} (671B).
MiniMax-M3 employs block-sparse attention in 57 of its
60 layers, with 128 routed experts (top-4).
DeepSeek-V3.2 uses token-level sparse attention with
2,048 selected tokens per query, 256 routed experts
(top-8), and one shared expert. Model weights are stored in FP8 and dequantized during training. We use the native BF16 format for both main KV and
index keys in MiniMax-M3, and FP8 in DeepSeek-V3.2. We further evaluate GLM-5.2~\cite{zeng2026glm} and Qwen3.8-Next~\cite{qiu2026design}
to evaluate \tool{} across
different attention architectures.

Due to GPU resource constraints, our main experiments
train rank-32 LoRA adapters~\cite{hu2021lora} on attention
projections, dense MLPs, and shared experts.
LoRA has been shown to achieve comparable RL performance
to full-parameter training~\cite{schulman2025lora}
and is adopted by existing RL services~\cite{thinkingmachines_tinker}.
LoRA preserves the sparse attention and MoE execution
patterns targeted by our optimizations.
We also evaluate full-parameter training on a subset
of model layers.

\begin{figure}[t]
    \centering
    \includegraphics[width=\linewidth]{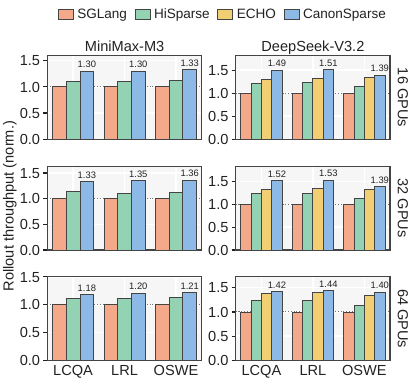}
    \caption{Rollout throughput across models, workloads and GPU configurations, normalized to SGLang.}
    \label{fig:eval-rollout}
\end{figure}

\noindent\textbf{RL pipeline setup.}
We use workloads from LongCodeQA (LCQA)~\cite{rando2025longcodebench}, OpenSWE (OSWE)~\cite{ahmad2026openswetrace} and LoongRL (LRL)~\cite{wang2026loongrl}, covering code understanding, agentic software engineering, and multi-document searching. Following the data construction method of LoongRL,
we construct $\sim$ 512K-token prompts using distractor passages
from the dataset. We use GRPO~\cite{shao2024deepseekmath} with a group
size of 8, 4 groups per DP instance, and a maximum generation length of 8K tokens. Unless otherwise specified, we allow two additional
expert replicas per GPU per MoE layer during training. Each RL iteration performs one single optimizer update
after accumulating gradients across all trajectories.

Long-context workloads impose high memory demands and
limit rollout batch sizes, reducing the effect of long-tail trajectories. Prior studies also highlight the sensitivity of
long-horizon RL to off-policy mismatch
~\cite{li2025trust, liuspeed}.
We therefore focus our end-to-end evaluation on
synchronous RL, while our training optimizations
also apply to asynchronous pipelines.

\subsection{Overall Improvement}

\noindent\textbf{End-to-end pipeline throughput.}
Figure~\ref{fig:e2e} compares synchronous GRPO throughput
across different combinations of rollout and training
optimizations.
We use SGLang~\cite{zheng2024sglang} and
Megatron~\cite{shoeybi2019megatron} as the default
RL pipeline following verl~\cite{sheng2025hybridflow}.
HiSparse~\cite{xie2026hisparse} and ECHO~\cite{wang2025echo}
optimize rollout through KV cache offloading, while
ReLibra~\cite{jin2026relibra} optimizes expert placement
through routing replay.
We also combine ReLibra with our compact selection
replay (HiSparse + ReLibra + Replay).

\tool{} achieves up to 2.09$\times$ and 2.64$\times$ speedup over the default pipeline on
MiniMax-M3 and DeepSeek-V3.2. The larger gains on DeepSeek-V3.2 stem from its more
expensive indexer computation.
Compared with the strongest baseline, \tool{} achieves a
further 1.06--1.21$\times$ speedup.

\begin{figure}[t]
    \centering
    \includegraphics[width=\linewidth]{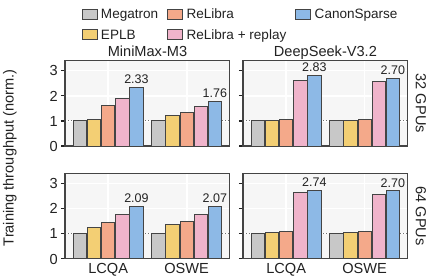}
    \caption{Training (LoRA) throughput across models, workloads, and GPU configurations, normalized to Megatron.}
    \label{fig:eval-train}
\end{figure}

\noindent \textbf{Rollout improvement}. Figure~\ref{fig:eval-rollout} shows the rollout throughput
across different models, workloads, and GPU configurations.
\tool{} consistently outperforms SGLang, achieving up to
1.36$\times$ and 1.53$\times$ higher throughput on
MiniMax-M3 and DeepSeek-V3.2, respectively.
Even compared with ECHO, which exploits sparse attention
for KV cache offloading, \tool{} achieves up to
1.15$\times$ speedup. That is because \tool{} further exploits selection replay
within rollout groups, enabling lower indexing overhead.

\noindent \textbf{Training improvement}. Figure~\ref{fig:eval-train} compares training throughput
normalized to Megatron.
EPLB~\cite{deepseek2025eplb} cannot capture
context-dependent routing variations, while ReLibra
suffers from limited communication locality due to
fixed token placement.
\tool{} achieves up to 2.33$\times$ and 2.83$\times$
training speedup on MiniMax-M3 and DeepSeek-V3.2,
respectively.
Selection replay accounts for most of the improvement
on DeepSeek-V3.2 due to its expensive indexer computation.
Joint token and expert placement provides up to
1.22$\times$ additional speedup over ReLibra with
the same selection replay.

The training results also provide insights into asynchronous
RL pipelines. Even with replay and token-expert optimization, the training stage takes $\sim$3.1--5.6$\times$ as long as the rollout stage in long-context workloads. Accelerating training with \tool{}
can therefore also improve the throughput of both one-step
off-policy~\cite{zhong2025streamrl} and fully asynchronous
RL pipelines~\cite{fu2026areal,sheng2026laminar}.

\noindent\textbf{Impact on rollout--training consistency.}
We measure per-token KL divergence and mean absolute
log-probability difference $|\delta|$ between rollout
and training.
As shown in Table~\ref{tab:eval-consistency}, \tool{}
achieves the lowest mismatch on both models.
Both selection and expert routing replay improve
consistency. Selection replay provides larger gains
on MiniMax-M3 than on DeepSeek-V3.2, as each selection
discrepancy affects an entire token block rather than
an individual token.
With routing replay enabled, lossy selection using
LeanSparse during rollout increases KL on both models
compared with exact selection under the same protocol,
highlighting the importance of lossless index pruning
in RL.

\providecommand{\cmark}{\ding{51}}
\providecommand{\xmark}{\ding{55}}
\providecommand{\meanstd}[2]{}

\renewcommand{\meanstd}[2]{%
    \raisebox{0pt}%
    [\dimexpr\height+2pt\relax]%
    [\dimexpr\depth+2pt\relax]{%
        \shortstack[c]{#1\\[1pt]{\scriptsize $\pm$#2}}%
    }%
}

\begin{table}[t]
    \centering
    \caption{Rollout--training mismatch measured by per-token
     KL divergence ($10^{-3}$) and absolute log-probability
     difference $|\delta|$. Values are mean $\pm$ std within a batch (lower is better).}
    \label{tab:eval-consistency}
    \setlength{\tabcolsep}{3pt}
    \renewcommand{\arraystretch}{1.3}
    \scalebox{0.9}{%
    \begin{tabular}{@{}lcccccc@{}}
        \toprule
        & \multicolumn{2}{c}{Exact Replay}
        & \multicolumn{2}{c}{MiniMax-M3}
        & \multicolumn{2}{c}{DeepSeek-V3.2} \\
        \cmidrule(lr){2-3}
        \cmidrule(lr){4-5}
        \cmidrule(l){6-7}
        Method & Selection & Routing
        & KL & $|\delta|$ & KL & $|\delta|$ \\
        \midrule

        \rowcolor{black!4}
        verl & \xmark & \xmark
        & \meanstd{16.7}{5.0}
        & \meanstd{0.081}{0.017}
        & \meanstd{11.2}{2.5}
        & \meanstd{0.061}{0.012} \\

        \arrayrulecolor{black!15}\hline
        \rowcolor{black!1}
        Miles & \cmark & \xmark
        & \meanstd{10.5}{2.6}
        & \meanstd{0.064}{0.012}
        & \meanstd{10.0}{2.2}
        & \meanstd{0.058}{0.012} \\

        \hline
        \rowcolor{black!4}
        ReLibra & \xmark & \cmark
        & \meanstd{9.8}{2.6}
        & \meanstd{0.063}{0.013}
        & \meanstd{4.6}{1.0}
        & \meanstd{0.040}{0.009} \\

        \hline
        \rowcolor{black!1}
        \shortstack[l]{LeanSparse\\+ ReLibra}
        & \xmark & \cmark
        & \meanstd{18.1}{6.6}
        & \meanstd{0.075}{0.015}
        & \meanstd{7.3}{4.4}
        & \meanstd{0.047}{0.014} \\

        \hline
        \rowcolor{black!7}
        \textbf{\tool{}} & \cmark & \cmark
        & \meanstd{\textbf{5.1}}{1.0}
        & \meanstd{\textbf{0.047}}{0.009}
        & \meanstd{\textbf{4.1}}{0.9}
        & \meanstd{\textbf{0.038}}{0.009} \\

        \arrayrulecolor{black}
        \bottomrule
    \end{tabular}}
\end{table}

% \begin{table}[t]
%     \centering
%     \caption{Rollout--training mismatch measured by per-token
%     KL divergence ($10^{-3}$) and absolute log-probability
%     difference $|\delta|$. Values are mean $\pm$ std within a batch (lower is better).}
%     \label{tab:eval-consistency}
%     \setlength{\tabcolsep}{3pt}
%     \renewcommand{\arraystretch}{1.3}
%     \scalebox{0.95}{%
%     \begin{tabular}{@{}lcccccc@{}}
%         \toprule
%         & \multicolumn{2}{c}{Replay}
%         & \multicolumn{2}{c}{MiniMax-M3}
%         & \multicolumn{2}{c}{DeepSeek-V3.2} \\
%         \cmidrule(lr){2-3}
%         \cmidrule(lr){4-5}
%         \cmidrule(l){6-7}
%         Method & Selection & Routing
%         & KL & $|\delta|$ & KL & $|\delta|$ \\
%         \midrule

%         \rowcolor{black!4}
%         verl & \xmark & \xmark
%         & \meanstd{14.6}{9.2}
%         & \meanstd{0.070}{0.042}
%         & \meanstd{8.2}{4.1}
%         & \meanstd{0.053}{0.019} \\

%         \arrayrulecolor{black!15}\hline
%         \rowcolor{black!1}
%         ReLibra & \xmark & \cmark
%         & \meanstd{7.4}{4.9}
%         & \meanstd{0.051}{0.033}
%         & \meanstd{3.6}{1.4}
%         & \meanstd{0.036}{0.012} \\

%         \hline
%         \rowcolor{black!7}
%         \textbf{\tool{}} & \cmark & \cmark
%         & \meanstd{\textbf{4.9}}{2.7}
%         & \meanstd{\textbf{0.043}}{0.026}
%         & \meanstd{\textbf{3.5}}{1.5}
%         & \meanstd{\textbf{0.036}}{0.012} \\

%         \arrayrulecolor{black}
%         \bottomrule
%     \end{tabular}}
% \end{table}

\begin{figure}[t]
    \centering
    \includegraphics[width=\linewidth]{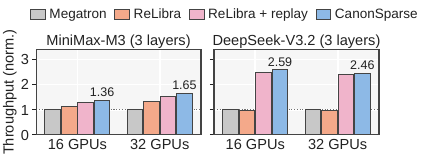}
    \caption{Full-parameter training throughput on three layers of each model, normalized to Megatron.}
    \label{fig:eval-full}
\end{figure}

\noindent\textbf{Full-parameter partial training.} 
We also evaluate full-parameter training on a subset of
three layers from each model using AdamW.
Figure~\ref{fig:eval-full} shows that \tool{} achieves
up to 1.65$\times$ and 2.59$\times$ speedup on the two models, respectively.

Full-parameter training introduces weight gradient computation,
aggregation, and optimizer updates.
Expert replication also requires synchronization with
each expert's home GPU maintaining its optimizer state.
On 32 GPUs, expert synchronization accounts for only
12\% and 5\% of Megatron's training time on the two models,
respectively, compared with 64\% for MoE execution on
the former and 43\% for indexer computation on the latter.
Even after eliminating indexer computation, MoE execution
still accounts for approximately 42\% of the remaining
training time.
These results demonstrate the continued importance of
replay-based optimizations.

\begin{figure}[t]
    \centering
    \includegraphics[width=\linewidth]{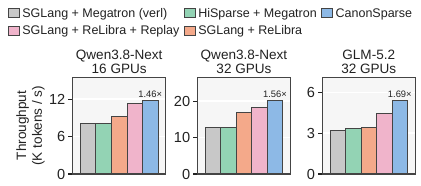}
    \caption{End-to-end RL throughput on models with different attention architectures on LongCodeQA dataset.}
    \label{fig:eval-newmodels}
\end{figure}

\noindent\textbf{More model evaluations.}
We further evaluate \tool{} on GLM-5.2 and Qwen3.8-Next.
GLM-5.2 shares sparse selections across layers, thus limiting
the benefits of indexer optimization. Qwen3.8-Next combines linear attention (75\% of layers) with sparse attention. Linear attention also allows
flexible token placement but introduces additional
communication of recurrent states upon token redistribution.
As shown in Figure~\ref{fig:eval-newmodels}, \tool{}
achieves up to 1.69$\times$ and 1.56$\times$ end-to-end
speedup on the two models, respectively, demonstrating
its effectiveness across different attention architectures.

\subsection{Ablation Study and Analysis}
\label{sec:ablation}

\begin{figure}[t]
    \centering
    \includegraphics[width=\linewidth]{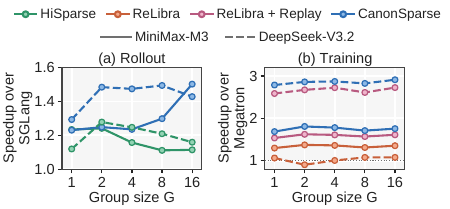}
    \caption{Rollout and training speedups across different
    GRPO group sizes on LongCodeQA dataset.}
    \label{fig:eval-gsweep}
\end{figure}

\noindent \textbf{Improvement across different group sizes}. Figure~\ref{fig:eval-gsweep} shows the rollout and training
speedups as the group size increases from 1 to 16.
On MiniMax-M3, larger groups provide more query information
for subspace construction, improving pruning efficiency.
The rollout speedup increases from 1.23$\times$ to
1.50$\times$.
DeepSeek-V3.2 shows smaller gains from increasing the
group size, but still benefits from group-based replay.
Training speedups remain relatively stable across group
sizes.
Even without group-level reuse ($G=1$), \tool{} achieves
consistent improvements in both rollout and training.

\begin{figure}[t]
    \centering
    \includegraphics[width=\linewidth]{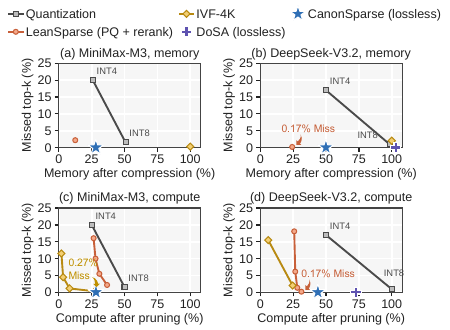}
    \caption{Trade-offs between selection accuracy
and indexer memory and computation costs across different methods.}
    \label{fig:eval-index}
\end{figure}

\noindent\textbf{Group-based rollout selection replay.}
Figure~\ref{fig:eval-index} compares indexer optimization
methods on LCQA in memory footprint, computation cost,
and top-$k$ selection accuracy averaged across tokens
and sparse attention layers.
Quantization reduces index key precision to INT4.
LeanSparse~\cite{pan2026leansparse} ranks keys using
product-quantized (PQ)~\cite{jegou2010product} scores
and exactly rescores 2K--16K candidates.
IVF~\cite{sivic2003video}, widely used in vector
search~\cite{douze2025faiss} and RAG systems~\cite{hu2025hedrarag},
partitions keys into 4,096 clusters and searches
16--1,024 clusters per query.
DoSA~\cite{meng2026dosa} performs pruning using
score bounds from past selections
within one trajectory, but retains all index keys on the GPU.

LeanSparse effectively compresses index keys, while IVF
reduces computation costs, both at the expense of selection
accuracy.
On DeepSeek-V3.2, even a top-$k$ miss rate of 0.17\%
with LeanSparse (3.5 missed entries per selection)
results in selection errors in an average of 40 out of
61 layers (66\%) per generated token.
Such errors can propagate across layers and decoding steps,
exacerbating rollout--training mismatch in RL.
In contrast, \tool{} reduces both indexer memory and
computation costs while preserving exact selections.

\noindent\textbf{Compact sparse selection replay.}
We compare \tool{} with four lossless replay formats:
(1) \emph{Index list}, used by Miles~\cite{miles2026},
stores selections as INT32 indices;
(2) \emph{Adjacent difference} stores selection changes
between consecutive tokens;
(3) \emph{Window intersection} stores common indices
within a window and per-token residuals;
and (4) \emph{zstd}~\cite{collet2018zstandard} compresses
index lists using NVIDIA nvCOMP~\cite{nvcomp}.
All methods store shared prompt selections only once
per rollout group. We separately evaluate the replay
log sizes for all tokens and generated tokens.

\begin{figure}
    \centering
    \includegraphics[width=\linewidth]{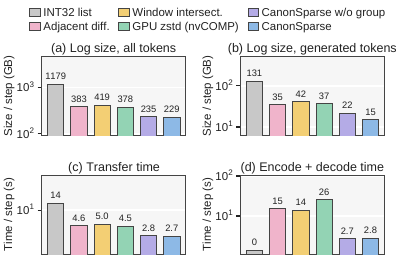}
    \caption{Comparison of sparse selection replay formats on Deepseek-V3.2 and LongCodeQA dataset:
    (a) overall replay log size, (b) replay log size of
    generated tokens, (c) data transfer time, and
    (d) encoding and decoding time.}
    \label{fig:compress}
\end{figure}

As shown in Figure~\ref{fig:compress}, \tool{} reduces
the overall replay log size by 5.1$\times$ over INT32
lists. Group-level union further reduces the log size
of generated tokens by 32\%, with potentially greater
benefits for longer generations.
\tool{} also achieves the lowest replay overhead,
taking 2.7 seconds for data transfer and 2.8 seconds
for reconstruction per RL step.

\begin{figure}[t]
    \centering
    \includegraphics[width=\linewidth]{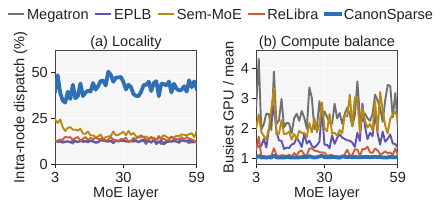}
    \caption{Effectiveness of token and expert placement: (a) communication locality and (b) expert workload imbalance.}
    \label{fig:eval-token-placement}
\end{figure}

\noindent \textbf{Token and expert placement optimization}. Figure~\ref{fig:eval-token-placement} compares the average communication locality and workload balance of different
placement strategies on MiniMax-M3 using 512K-token
sequences from LCQA and OSWE. Each GPU has two additional expert replica slots per MoE layer.
Megatron~\cite{shoeybi2019megatron}, EPLB~\cite{deepseek2025eplb}, and ReLibra~\cite{jin2026relibra} retain the default token
placement while adopting different expert strategies.
Sem-MoE~\cite{li2026sem-moe} jointly places tokens and experts based on
token-expert affinities learned offline.

ReLibra improves workload balance but remains limited
in communication locality.
Sem-MoE's offline affinities capture only 28--32\% of
actual expert selections in long contexts.
With replay-guided joint placement, \tool{} reduces
cross-node dispatch by approximately one third and keeps
the busiest GPU within 3\% of the mean across layers.

\begin{figure}[t]
    \centering
    \includegraphics[width=0.95\linewidth]{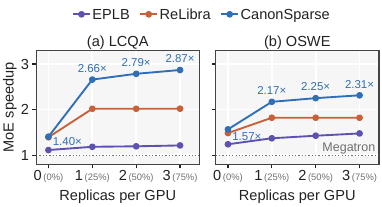}
    \caption{MoE speedup over Megatron (no replica) under different
    expert replica budgets on different datasets.}
    \label{fig:eval-replica}
\end{figure}

\noindent \textbf{Improvement across different expert replicas}. Figure~\ref{fig:eval-replica} compares \tool{} with EPLB
and ReLibra under different expert replica budgets.
All three systems receive the same replica budget.
Larger replica budgets expand the optimization space
of joint token and expert placement, allowing \tool{}
to simultaneously improve communication locality and
workload balance. In contrast, ReLibra quickly saturates
as its fixed token placement limits the benefits of
additional replicas.
\tool{} achieves up to 1.42$\times$ speedup over ReLibra,
with larger gains on workloads with more skewed expert
load distributions. We evaluate replica budgets below 100\% of the original
expert memory. Larger budgets would allow the use of
data parallelism with a smaller expert parallelism size.

\noindent\textbf{Additional cost of joint optimization.} Our CPU planner takes approximately 15 seconds
for a 512K-token sequence with $\rho=4$ using 16 processes.
Token redistribution increases sparse attention time
by at most 5.5\%, introducing at most 2.5\% overhead
to the training step.
These overheads are small compared with the savings
from MoE optimization.

\section{Conclusion}

We present \tool{}, a replay-based RL system that
exploits sparse computation patterns within and across
rollout and training. Through lossless index pruning,
compact sparse selection replay, and joint token-expert
placement, \tool{} achieves up to $2.64\times$ end-to-end
speedup, demonstrating the benefits of replay-based
optimization for long-context RL.

%-------------------------------------------------------------------------------
\bibliographystyle{plain}
\bibliography{ref}

%%%%%%%%%%%%%%%%%%%%%%%%%%%%%%%%%%%%%%%%%%%%%%%%%%%%%%%%%%%%%%%%%%%%%%%%%%%%%%%%
\end{document}